\documentclass[acmsmall,screen]{acmart}

\usepackage{tabularx}
\usepackage{array}
\usepackage{makecell}
\usepackage{tikz}
\usetikzlibrary{positioning,decorations.pathreplacing,calc}
\newcolumntype{L}{>{\raggedright\arraybackslash}X}

\setcopyright{none}
\acmJournal{TOCE}

\begin{document}

\title[The Half-Life of a Syllabus]{The Half-Life of a Syllabus: Software Change, Content Decay and Workload Allocation in Computing Education}

\author{R. J. Lyon}
\orcid{0000-0003-3776-2087}
\correspondingauthor
\affiliation{%
  \institution{Liverpool John Moores University}
  \city{Liverpool}
  \country{United Kingdom}}
\email{R.Lyon@ljmu.ac.uk}

\author{B. Abdulaimma}
\orcid{0000-0002-0394-1303}
\affiliation{%
  \institution{Liverpool John Moores University}
  \city{Liverpool}
  \country{United Kingdom}}
\email{B.T.Abdulaimma@ljmu.ac.uk}

\author{M. H. Eiza}
\orcid{0000-0001-9114-8577}
\affiliation{%
  \institution{Liverpool John Moores University}
  \city{Liverpool}
  \country{United Kingdom}}
  \email{M.HashemEiza@ljmu.ac.uk}
  
\author{M. Evans}
\orcid{0009-0001-3651-8050}
\affiliation{%
  \institution{Liverpool John Moores University}
  \city{Liverpool}
  \country{United Kingdom}}
\email{M.R.Evans@ljmu.ac.uk}

\author{P. Fergus}
\orcid{0000-0002-7070-4447}
\affiliation{%
  \institution{Liverpool John Moores University}
  \city{Liverpool}
  \country{United Kingdom}}
\email{P.Fergus@ljmu.ac.uk}

\author{H. Francis}
\orcid{0000-0002-5708-8010}
\affiliation{%
  \institution{Liverpool John Moores University}
  \city{Liverpool}
  \country{United Kingdom}}
\email{H.Francis@ljmu.ac.uk}

\author{D. Lamb}
\orcid{0000-0003-0842-5671}
\affiliation{%
  \institution{Liverpool John Moores University}
  \city{Liverpool}
  \country{United Kingdom}}
\email{D.J.Lamb@ljmu.ac.uk}

\author{K. Lever}
\orcid{0009-0003-8920-5335}
\affiliation{%
  \institution{Liverpool John Moores University}
  \city{Liverpool}
  \country{United Kingdom}}
\email{K.E.Lever@ljmu.ac.uk}

\author{M. M. Memon}
\orcid{0000-0003-3921-0104}
\affiliation{%
  \institution{Liverpool John Moores University}
  \city{Liverpool}
  \country{United Kingdom}}
\email{M.M.Memon@ljmu.ac.uk}

\author{N. Shone}
\orcid{0000-0002-7920-9434}
\affiliation{%
  \institution{Liverpool John Moores University}
  \city{Liverpool}
  \country{United Kingdom}}
\email{N.Shone@ljmu.ac.uk}

\author{K. Stamp}
\orcid{0000-0002-0351-6825}
\affiliation{%
  \institution{Liverpool John Moores University}
  \city{Liverpool}
  \country{United Kingdom}}
  \email{K.A.Stamp@ljmu.ac.uk}
  
\author{M. Taylor}
\orcid{0000-0002-5647-426X}
\affiliation{%
  \institution{Liverpool John Moores University}
  \city{Liverpool}
  \country{United Kingdom}}
\email{M.J.Taylor@ljmu.ac.uk}

\begin{abstract}
Workload allocation models (WAMs) in UK universities convert teaching duties into hours using fixed allowances known as tariffs. As these are usually the same across disciplines, they imply that teaching materials need similar upkeep whatever their content. We examine whether this holds for computing, where materials depend upon software that changes on schedules set outside an educator's control. Using 2,341 dated software release and end-of-support events, we model eight types of computing course written between 2000 and 2020, and a hypothetical `baseline' course that depends only upon the operating system. Over five-year periods we count how often each must be checked to stay current, and how often each is forced to change as software ceases to be supported. From these counts we estimate each course's rate of change, and its half-life, the time by which there is a 50\% chance that its software has changed. Using these measured rates, we then simulate the time needed to check teaching materials after each change, and to repair those that break, across a wide range of costs grounded in published allowances and software engineering research. The fastest-changing courses, in data science, machine learning and deep learning, required a median of 1.4 to 1.5 hours of maintenance a year for every contact hour, 0.8 to 0.9 hours more than the baseline. This is close to the most generous preparation allowance for repeated teaching in the frameworks examined, and every software-dependent course needed more than the smallest. Under a uniform tariff, maintenance alone can therefore absorb the entire preparation allowance, leaving no time to prepare the teaching itself. This is before accounting for conceptual change, as new ideas and methods enter the discipline, or several other known costs. Because the same workload and progression frameworks apply to all academic staff, a burden that falls so heavily on computing educators raises questions of equity and wellbeing. Time spent on maintenance is time lost to other teaching duties, career development and rest. We consider where unallocated maintenance time comes from and make recommendations for workload allocation.
\end{abstract}



\maketitle
\renewcommand{\shortauthors}{Lyon et al.}
\section{Introduction}\label{sec:intro}

In the UK, higher education refers to study for undergraduate and postgraduate degrees at universities and other degree-awarding providers. Academic workload allocation is the process by which these providers convert the duties of academic staff into hours. Teaching, research, administration and other duties are each assigned a notional time cost, and these costs are summed to determine whether an individual's workload is reasonable. The time costs are known as `tariffs'. The frameworks that apply them are known as workload allocation models (WAMs). Degrees are taught through modules, units of study usually lasting one semester or one academic year. For teaching, a tariff typically attaches a fixed allowance of preparation time to each hour of scheduled contact with students on a module. This allowance is intended to cover work such as preparing sessions and, in many models, assessment and marking. Models of this kind are widely used in UK universities, and whilst several are published, they differ considerably between institutions (see Section~\ref{sec:allocation}). Within an institution, however, the allowance rarely varies by discipline, or with the rate at which teaching materials go out of date. This is a reasonable simplification where materials change slowly, but less so where teaching depends upon software, which can change without warning and leave materials unusable.

Most computing educators will have experienced a disruptive software change that incurred significant maintenance costs. A recent example from the first author's teaching shows how easily this can happen, and what the consequences can be. The example concerns a business intelligence module whose lab sessions were using the automated machine learning (AutoML) feature of Microsoft Power BI. In April 2024, Microsoft withdrew the feature and moved the functionality to its newer Fabric platform \citep{microsoftautoml2024a,microsoftautoml2024b}. The withdrawal inadvertently broke several lab sessions, for which there were only three possible fixes. The first, reverting to an earlier, unsupported version of Power BI, was ruled out for security and compliance reasons. The second, deploying Fabric for a single feature, would have been a poor use of limited resources. The third, a rapid pivot to Python-based alternatives, was the most practical and so was adopted, though it meant writing and testing new learning materials. The time cost of this unexpected maintenance was significant yet invisible. All of this followed from a single change made outside an educator's control.

Episodes such as this are not unusual in computing education. A laboratory exercise is often, in effect, a small piece of software. Whether it works depends upon a chain of external components: a programming language, software libraries, vendor products, and the operating system installed on institutional machines. Each of these can change without warning, and a single change can break an exercise even though the ideas it teaches remain the same. We refer to this as `instrumental decay', to distinguish it from `conceptual decay', the gradual change in what a discipline knows and teaches. Together we describe these as `content decay', the loss of value in teaching materials between one delivery of a course and the next.

Content decay is a property of teaching materials, and its rate varies from course to course. Some courses naturally decay faster than others, depending upon how heavily their materials rely upon software and other external components. Following the idea that knowledge has a measurable half-life \citep{arbesman2012}, we summarise this rate as the half-life of a computing course: the time by which there is a 50\% chance that its underlying software has changed (Section~\ref{sec:model}). This work assumes that such decay is undesirable, and must be corrected if courses are to remain current. It further assumes that computing courses, and others that rely heavily upon software, are particularly vulnerable to content decay which takes time to correct. The effect has been noted in other disciplines, such as computational astrophysics \citep{besla2019}, and plausibly extends to many computing-adjacent fields. For those working in computing education the decay is self-evident. We seek to provide evidence of its existence and a framework for measuring it. We therefore ask two research questions. How often does the software behind typical computing courses change, compared with a course depending only upon the operating system? And how much maintenance time does that change imply, relative to the preparation time WAMs allocate?

Our approach proceeds in four steps following a review of related work in Section~\ref{sec:related}. First, we examine how workload allocation models assign time to teaching (Section~\ref{sec:allocation}) and how the software behind teaching materials changes (Section~\ref{sec:sources}). From there, we argue that teaching materials require maintenance, and that workload allocation models do not allocate adequate time for it. Second, we develop a simple model of content decay that relates the rate at which software changes, to the time needed to maintain teaching materials (Section~\ref{sec:model}). Third, we measure that rate empirically, from publicly available data, showing that the software underlying computing courses changes often (Sections~\ref{sec:experiments} and~\ref{sec:results}), particularly when compared with a baseline course whose only software dependency is the operating system. Every course meets at least this level of change, including those that make little use of software. The baseline represents the common ground between computing courses and all others. Fourth, we use the measured rates of change to simulate the maintenance time they imply in practice (Section~\ref{sec:maintenance}). We do not attempt precise estimates of maintenance hours for specific courses. Our aim is to show that the maintenance burden exists, that it varies systematically between course types, and that estimates of it are large relative to the time tariffs provide despite omitting several known costs. The burden is currently largely invisible to workload allocation. This matters for equity, because it falls predominantly on staff whose teaching depends upon software. Yet in UK higher education, for example, these staff are employed on the same contracts as colleagues whose teaching materials change comparatively slowly. Software-dependent teaching must keep pace with what employers need from graduates in a rapidly advancing field, but both groups are judged against the same key performance metrics and progression criteria. Every hour spent on maintenance is therefore an hour not spent improving teaching, or on the research and scholarship upon which progression depends. Maintenance also adds to workloads already associated with stress and poor wellbeing across the sector \citep{kinman2023,wray2021}. Section~\ref{sec:discussion} discusses these consequences and common objections, Section~\ref{sec:recommendations} sets out recommendations, Section~\ref{sec:limitations} notes the limitations, and Section~\ref{sec:summary} summarises the work.
\section{Related work}\label{sec:related}

Most of the ideas built upon here are established. That knowledge goes out of date at a measurable rate, and so can be said to have a half-life, is a long-standing idea popularised by \citet{arbesman2012}. Software decays in a similar way. \citet{parnas1994} argued that programs age partly because their environment changes around them, \citet{eick2001} found empirical evidence of `code decay', and Lehman's laws of software evolution hold that a program used in the real world must be continually adapted, or become progressively less useful \citep{lehman1980}. In scientific computing, \citet{hinsen2019} described how code can stop working although it has not itself changed, because the software beneath it has, a process he called `software collapse'. Studies of the Python ecosystem also show how such change affects individual programs. As framework interfaces evolve between releases, code written for one version may not run on another \citep{zhang2020}, and features that programs rely upon are often deprecated and removed, not always with clear notice \citep{wangj2020}. Other changes are harder to detect. A change to a default setting, for example, can alter the behaviour of code without causing it to fail \citep{montandon2025}, so programs must be checked before use. Keeping pace with such change takes time and has a recognised cost. The `technical debt' metaphor describes the cost of postponing repair \citep{cunningham1992}, research on `technical lag' measures how far deployed software falls behind current releases \citep{gonzalezbarahona2017,zerouali2019}, and recent work treats that lag as a latent form of technical debt \citep{panter2026}. Teaching materials that depend upon software are vulnerable to all of these problems. A laboratory exercise dependent on software that experiences regular change can stop working, behave differently without warning, or fall steadily behind current practice. Instrumental decay, as defined here, is software ageing applied to teaching materials, and correcting it carries a cost measurable in time.

Educators have observed this cost. Instructors of large data science courses report that keeping technical material up to date involves substantial behind-the-scenes work. This includes managing the often intricate dependencies between components \citep{lau2022}, which some have proposed tracking with software engineering tools \citep{lauguo2022}. Whatever tools are used, the work must still be resourced, and developers of open training materials observe that they often become outdated because their maintenance is not funded \citep{savonen2022}. The problem is also felt beyond computing. A community white paper in computational astrophysics recommended paid course maintainers, as computational tools change far faster than the underlying physics \citep{besla2019}. These works support our view that the problem exists, but they do not measure how often the software behind course materials changes, nor relate the maintenance it requires to workload allocation. Research on WAMs, for its part, has examined their design, fairness and effect on staff satisfaction \citep{burgess2003,barrett2007,vardi2009}. Such work has also argued that time-based models are credible only when their allocations are realistic \citep{kenny2014,kenny2021}. \citet{kenny2017} went further, deriving time standards for teaching tasks from a national survey of Australian academics. Such work is important, but it does not consider the cost of maintaining teaching materials specifically, or how that cost varies between disciplines.

Taken together, this work shows that software decays, that keeping teaching materials current takes substantial effort, and that workload allocations are credible only when they reflect the time tasks actually take. What it does not show is what maintenance effort looks like in practice and how often that effort is needed. There appears to be little work on how the time needed to prepare teaching varies with the rate at which its materials change too. Conversely, research on software change measures how often changes occur, but not the cost of those changes outside of a software engineering context. To the best of our knowledge no prior work (i) counts the software changes affecting typical computing courses from public release and end-of-support data, (ii) compares those counts with a baseline course depending only upon the operating system, or (iii) relates the result to the preparation tariffs used in workload allocation. The next section begins this work by examining how WAMs allocate time to teaching, and whether they account for maintenance.
\section{Workload allocation and unallocated maintenance}\label{sec:allocation}
Maintenance time can only be judged against the time from which it must be found. We therefore first summarise how workload models allocate an academic's year. Some institutions publish their workload guidance \citep{bangor,nottingham2017,ucl}, though many do not. Where it is published, guidance generally expresses the year as a notional 1,500 to 1,650 hours, which several institutions describe as a planning figure rather than a contractual working period \citep{greenwich,hope2022,bristol2022,uclan2023,lboro,york,aberdeen}. Some also state that allocations should reflect the time an effective member of staff needs to do each task properly \citep{york,bristol2022}. Staff on teaching and research contracts are commonly allocated around 40\% of this time to teaching, 40\% to research and 20\% to other duties \citep{aberdeen,sussex2023}. This amounts to roughly 600 to 660 hours of teaching-related work a year. Research time may instead be allocated in fixed amounts, for example 80, 120 or 160 hours a year for independent research, and 25 hours for scholarly activity supporting curriculum development \citep{ljmu2025}. Irrespective of how the year is divided, teaching receives a fixed share of a fixed annual total, within which all teaching-related work, including any maintenance of teaching materials, must fit. Within that share, teaching allocations attach preparation time to each hour of scheduled teaching. One institution adds 0.6 hours for preparation, assessment and marking, rising to 1.2 hours for large cohorts, less experienced staff or a module's first year \citep{bolton2021,bolton2023}. Another has used a `1+1' model since 2005, allowing an hour of preparation and marking for groups of up to 30 \citep{wolverhampton2024}. Elsewhere, 1.5 hours of preparation is allowed, with discretionary increases where modules must be reworked for external changes such as digital accessibility \citep{brookes2025}. Reported tariffs for repeated teaching range from about 0.6 to 1.5 hours per hour taught, with more allowed for new material and for staff new to teaching \citep{lboro,bolton2023,sussex2023,york}. A few frameworks also allow for differences between disciplines. Tariffs may be built from workload logs, with faculties able to vary hours for reasons including school size, student profile and the balance of teaching and research \citep{bristol2022}, or a framework may simply acknowledge that teaching loads differ between disciplines \citep{ucl}. Several name curriculum updating or development as an activity \citep{york,bristol2022,brookes2025}, yet in the published material the time allowed for updating does not vary with how often materials change. Any maintenance needed beyond these allowances must therefore come from other work, or from hours worked beyond the total.
\subsection{Where unallocated maintenance time comes from}
Over a year, the hours an academic works are divided between three broad categories recognised by WAMs: teaching, which covers preparation, delivery, assessment and related work; research; and other duties, such as administration and citizenship. The hours worked are the contracted hours plus any unpaid hours worked beyond contract. Thus
\begin{equation}\label{eq:identity}
  H_{\text{contract}} + H_{\text{unpaid}} = H_{\text{teach}} + H_{\text{research}} + H_{\text{other}} .
\end{equation}
A WAM sets out how the contracted hours should be divided between these categories. Maintenance of teaching materials has no term of its own. Most WAMs make no separate allocation for it, and where it is considered part of teaching, it forms an unstated part of the teaching allocation, a case considered shortly. Equation~\eqref{eq:identity} holds by definition and is not a hypothesis to be tested. Its value lies in what it implies when teaching materials need more maintenance than the teaching allocation can absorb. As the contracted hours are fixed, the extra time must be found in one of five ways: (i) less time is spent on other teaching work, (ii) less time is spent on research, (iii) less time is spent on other duties, (iv) more hours are worked without pay, or (v) the maintenance is not done, and is deferred to a later year. Which of these absorbs the cost of maintenance depends on the choices individuals make under competing pressures, such as promotion criteria, research expectations, student evaluations and personal limits. As the technical-debt metaphor \citep{cunningham1992} and research on technical lag \citep{zerouali2019} suggest, work deferred in one year usually has to be done later, often with more changes to reconcile at once.
\subsection{Does the preparation tariff already include maintenance?}\label{sec:included}
It can reasonably be argued that preparation tariffs already include time for keeping materials current, and some frameworks say so. A module leader's duties may include creating and regularly updating all module teaching materials, alongside assessment design, upkeep of virtual learning environment (VLE) resources, student support, resit marking and management of a teaching team. All of this may be funded from a single allowance, for example 12 hours plus half an hour per student for a standard module \citep{brookes2025}, or 62 hours in total for a 20-credit module of 100 students. Frameworks outside the UK take a similar view, including the annual updating and revision of module content within preparation time of 1.5 hours per contact hour \citep{ukzn2020}, or treating the continual review and updating of lecture material, readings and exercises as normal preparation, for which no additional allocation is normally made \citep{flinders2020}. Others instead allow additional development time where a module's content is substantially revised, such as 3 hours per contact hour of new undergraduate teaching and 5 hours for postgraduate taught teaching \citep{galway2018}. We accept that tariffs may be intended to cover some maintenance, but the considerations below suggest that this does not work in practice.

\begin{enumerate}
  \renewcommand{\labelenumi}{(\roman{enumi})}
  \item Within an institution, the allowance is normally the same for every subject. This will be too small where materials change often, and too large where they rarely change.
  \item Tariffs grow with contact hours or student numbers, whereas maintenance grows with the number of software-based exercises, the components each relies upon, and how often those components change. Modules with the same contact hours can therefore have very different maintenance needs. Discretionary increases for externally driven change show that such costs are recognised by some institutions \citep{brookes2025}.
  \item The maintenance share is not protected. Where preparation shares an allowance with marking \citep{bolton2023,wolverhampton2024}, or with other module duties \citep{brookes2025}, unplanned repair creates no new time, but displaces feedback, marking, student queries and preparation for the next session. Time spent editing and transcribing recorded lectures may also be taken from preparation time \citep{brookes2025}, i.e.\ software-related work absorbed into an existing allowance.
  \item Few tariffs are derived from measurement. Some frameworks state that tariffs should reflect the time needed to do a task properly \citep{bristol2022,york}, and may build them from workload logs \citep{bristol2022}. Yet the basis of others is not stated. An institution that considers maintenance already within its tariff could state what share is intended for it, and that share could then be evaluated objectively.
\end{enumerate}

\section{Sources of change in computing}\label{sec:sources}
Teaching materials in computing change for reasons largely outside the control of educators. This section describes those reasons, beginning with the software upon which materials depend and ending with knowledge itself. Together, these reasons set software-dependent materials apart from those that depend only upon the concepts they teach, in three ways. First, software-dependent materials fail differently. Materials that depend only on concepts become dated as those concepts change. In many subjects this happens slowly, and the materials remain usable until the educator chooses to update them. Software-dependent materials, by contrast, can stop working outright when a supplier or open-source maintainer makes a software change, even though nothing they teach has changed. When this happens, every student sees the failure. Second, they depend upon many components at once, from the programming language and libraries to vendor products, the operating system and tools within the VLE. A failure can arise from a change to any one of them, or from several interacting, and as changes may be silent, finding the cause can be costly. Third, they must change to stay current, even when nothing has broken. In England, all departments are measured by the outcomes of their graduates \citep{ofsb3}. In computing, however, those outcomes depend especially on what employers need, and those needs change with technology as businesses seek to stay competitive \citep{bis2016,shadbolt2016}. Materials that fall behind risk leaving graduates skilled in tools and methods that industry has moved beyond. Students notice this too, and may question the quality and value for money of their course. Such doubts may then be reflected in the National Student Survey (NSS), in which perceived teaching quality has been among the strongest predictors of overall satisfaction \citep{burgess2018}.
\subsection{Software releases and versions}
\begin{figure}[t]
  \centering
  \includegraphics[width=\linewidth]{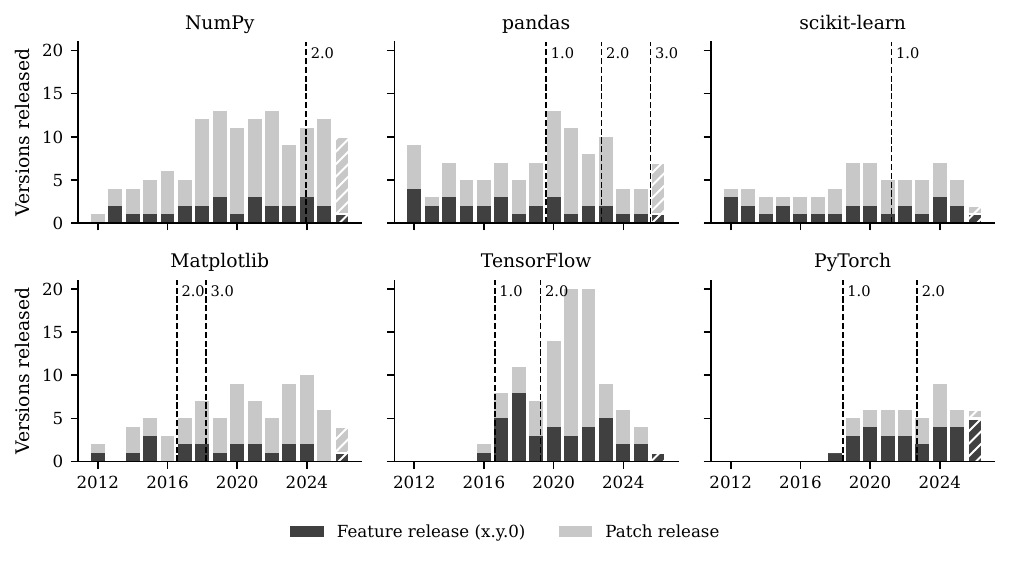}
  \Description{Six bar charts, one for each of NumPy, pandas, scikit-learn, Matplotlib, TensorFlow and PyTorch, showing the number of versions released each year from 2012 to 2026, split into feature releases and patch releases. The libraries released up to about 13 versions a year, and TensorFlow up to about 20. Dashed vertical lines mark the first release of each new major version, and the 2026 bars are hatched as the year is incomplete.}
  \caption{Bar charts showing the number of versions of six core teaching libraries published on PyPI per calendar year, split into feature releases (x.y.0) and patch releases. Dashed lines mark the first release of each new major version. Pre-releases are excluded, and 2026 (hatched) is a partial year. Early releases of TensorFlow and PyTorch were distributed outside PyPI, so their series begin in 2016 and 2018 respectively.}
  \label{fig:releases}
\end{figure}

Most teaching software is built from `libraries'. These are collections of ready-made code that programs call upon for common tasks. A data science course, for example, typically relies upon libraries for handling tables of data, numerical calculation and plotting. Each library is published in numbered versions, conventionally of three parts, written $x.y.z$. An increase in $z$ (a `patch' release) fixes errors, an increase in $y$ (a `feature' or minor release) adds capabilities, and an increase in $x$ (a `major' release) signals changes that may require code written for earlier versions to be modified. Before a feature is removed, it is usually first `deprecated', i.e.\ marked for removal in a later version, often with a warning whenever it is used. Users can avoid such changes by staying with an older version, but not indefinitely, as older versions eventually cease to be supported and receive no further fixes, including for security problems. Meanwhile, new versions appear frequently. Version histories from the Python Package Index (PyPI)\footnote{\url{https://pypi.org/pypi/<package>/json}, retrieved 29\textsuperscript{th} September 2026.} show that, between 2016 and 2025, each of six libraries at the core of data science and machine learning teaching published between 44 and 104 new versions (Fig.~\ref{fig:releases}). These included 14 to 37 feature releases, and every library moved to at least one new major version. Most of these releases are meant to leave existing code working, but not all do. When a feature is removed, users may also receive little warning, as Python libraries often handle deprecation inconsistently \citep{wangj2020}.

\subsection{Why small changes combine to cause failures}
As most releases are designed to be compatible with earlier ones, we might expect change to incur a negligible maintenance cost. However, teaching materials depend upon many components at once, and small changes interact. Version numbers are also an unreliable guide to compatibility. Over seven years of releases in the Maven repository of Java libraries, \citet{raemaekers2017} found that around a third broke compatibility with earlier versions and, counter-intuitively, minor releases did so as often as major ones. The Python libraries most widely used in data science teaching show what this means in practice. NumPy 1.24 removed shorthand names that were common in older tutorials and notebooks, so that any exercise using them stopped with an error \citep{numpy124}. In scikit-learn 1.2, the Boston housing dataset, long a standard example for teaching regression, was removed \citep{sklearn12}. Exercises built around it had to be rewritten for a different dataset, along with their worked answers. Matplotlib 3.6 renamed a set of plotting styles, and code using the old names still ran, but displayed warnings that students had not been told to expect \citep{matplotlib36}. None of these was a major release, so their version numbers gave no sign that teaching materials might need to change.

Behaviour can also change when nothing has been renamed or removed. A change to a default setting can alter a program's results without raising any error. In one study of more than 500,000 applications, such changes potentially affected 35\% of projects using scikit-learn \citep{montandon2025}. An exercise may then run as before but produce results that differ from its worked answers, leaving students unsure whether the error is theirs or the materials'. Change also spreads through chains of dependencies, so that a course can be affected by software it never uses directly. NumPy 2.0, the library's first major release since 2006, changed its binary interface, so that packages built against earlier versions failed to load until rebuilt. It also altered some behaviour without any error message \citep{numpy200}. Courses using NumPy only through another library, such as pandas or scikit-learn, could therefore be affected without changing anything themselves. Executable materials such as Jupyter notebooks, widely used in data science teaching, are particularly fragile. Of roughly 860,000 notebooks that \citet{pimentel2019} re-executed, from 1.4 million collected from GitHub, about 24\% ran without errors and only about 4\% reproduced their original results.

Professional software development treats failures of this kind as expected, and guards against them. Software is routinely tested at several levels, from `unit' tests of individual components to `integration', `regression', `performance' and `acceptance' tests. Regression testing exists to provide confidence that changes do not harm existing behaviour, and test suites tend to grow as software evolves \citep{yoo2012}. Such effort would be hard to justify if small changes rarely caused failures. Testing is therefore a central part of software engineering, with a substantial share of time and tools set aside for it \citep{brooks1975}. Yet teaching materials are rarely tested in this way, even though many are, in effect, small pieces of software. They are usually checked only by hand, by an academic, shortly before use, as the time and tools to do more are seldom allocated. Problems that testing would catch early are therefore found late, often under time pressure. 
\subsection{Vendor products and institutional IT}
The libraries considered so far are open source, and their changes are publicly recorded. Commercial products change in the same way, but their suppliers can also withdraw features entirely, as the AutoML example in Section~\ref{sec:intro} shows. Even changes that leave a product's functions intact can break teaching materials. Statistics packages such as SPSS, used for teaching across many disciplines, are regularly updated \citep{ibmspss}. A redesigned menu changes nothing a student can calculate, yet step-by-step laboratory notes and screenshots may no longer match what students see. Change also arises within an institution, as IT services update desktop images, security settings and network configuration for good reasons such as security and compliance. Such changes can, however, disrupt teaching. In one example from the first author's teaching, an update to the managed desktop image appended the institution's domain name to every username entered in the remote desktop client. This blocked connections to machines outside the domain upon which a machine learning course depended. A workaround existed. From the service desk's perspective, the problem was resolved. For the educator, however, the fix created work. It had to be documented, explained in class and demonstrated to students, at a cost measured in hours. The service desk acted reasonably, as IT support teams are commonly assessed by how quickly incidents are closed, but closing an incident once a workaround exists can move the cost elsewhere. Software and institutional IT can also interact badly. Tools designed for personal machines may assume administrator rights or local storage that managed desktops restrict, so that installing packages or creating environments can fail unexpectedly. Small maintenance costs of this kind fall, normally unrecorded, upon academics and students, and can accumulate across a module and across a year. Some are far from small. In cyber security teaching, exercises may rely upon networks of deliberately vulnerable virtual machines \citep{schreuders2017}. A routine security update that removes a vulnerability can stop such an exercise working, though nothing it teaches has changed. Repair may then mean rebuilding and rechecking the whole environment.
\subsection{Knowledge decay}\label{sec:knowledge}
The sources of change described so far concern the tools used for teaching, but computing also differs in how quickly the knowledge being taught changes, though unevenly within the discipline. In many subjects, the core of an undergraduate syllabus is stable over long periods. Shakespeare's plays, for example, do not change, and the first-year cores of physics and chemistry are taught in recognisably the same form from one decade to the next. Every field revises its teaching as scholarship and research advance, but in such subjects new material displaces old in the undergraduate core slowly. The foundations of computing, such as discrete mathematics, the analysis of algorithms and the theory of computation, are similarly stable. In the applied areas that dominate employer demand, however, core content can change within the span of a degree. The transformer architecture was published in 2017 \citep{vaswani2017}, and by 2023 was covered in introductory machine learning textbooks \citep[e.g.][]{prince2023}. The joint ACM, IEEE Computer Society and AAAI curriculum guidelines for computer science, revised roughly once a decade \citep{kumar2024}, required no tier-1 core hours of artificial intelligence in 2013, whereas the 2023 edition expanded AI substantially, the authors of its AI component describing the difficulty of designing curricula for so rapidly advancing a field \citep{eaton2024}. Cyber security teaching must likewise keep pace with new threats and standards, from revisions to widely used lists of web application security risks \citep{owasp2025} to post-quantum cryptography standards finalised only in 2024 \citep{nistfips203}. Knowledge decay adds to instrumental decay, and the two interact, as new methods and ideas usually arrive with new software to support them. We do not model knowledge decay in this work. It is difficult to quantify and deserves its own separate attention. The pace of publication offers one possible measure. On 16 October 2026 alone, 862 papers were listed in arXiv's machine learning category \citep{arxivcslg2026}. Yet the volume of research is not the same as change in what must be taught, and relating the two is beyond the scope of this work.

\section{A model of content decay}\label{sec:model}
\begin{figure}[htp]
  \centering
  \begin{tikzpicture}[
      layer/.style={draw, rounded corners=2pt, text width=7.6cm, minimum height=0.72cm, align=center, font=\small},
      node distance=1.5mm]
    \node[layer, fill=gray!4] (l1) {1.\ Concept (e.g.\ gradient descent, normal forms)};
    \node[layer, fill=gray!12, below=of l1] (l2) {2.\ Code and materials (notebooks, lab sheets)};
    \node[layer, fill=gray!20, below=of l2] (l3) {3.\ Libraries and languages (e.g.\ pandas, Python)};
    \node[layer, fill=gray!30, below=of l3] (l4) {4.\ Vendor products (e.g.\ Power BI, cloud services)};
    \node[layer, fill=gray!40, below=of l4] (l5) {5.\ Institutional IT (desktop images, policies, VLE)};
    \draw[decorate, decoration={brace, amplitude=5pt}]
      ($(l1.north east)+(0.15,0)$) -- ($(l1.south east)+(0.15,0)$)
      node[midway, right=6pt, font=\footnotesize, align=left, text width=3.4cm] {Conceptual decay:\\set by the discipline};
    \draw[decorate, decoration={brace, amplitude=5pt}]
      ($(l2.north east)+(0.15,0)$) -- ($(l5.south east)+(0.15,0)$)
      node[midway, right=6pt, font=\footnotesize, align=left, text width=3.4cm] {Instrumental decay:\\set largely outside\\the discipline};
  \end{tikzpicture}
  \Description{A stack of five boxes, from top to bottom: concept; code and materials; libraries and languages; vendor products; and institutional IT. A brace beside the top box is labelled conceptual decay, set by the discipline. A brace beside the lower four boxes is labelled instrumental decay, set largely outside the discipline.}
  \caption{Diagram of the layers upon which a piece of computing teaching material depends.}
  \label{fig:layers}
\end{figure}
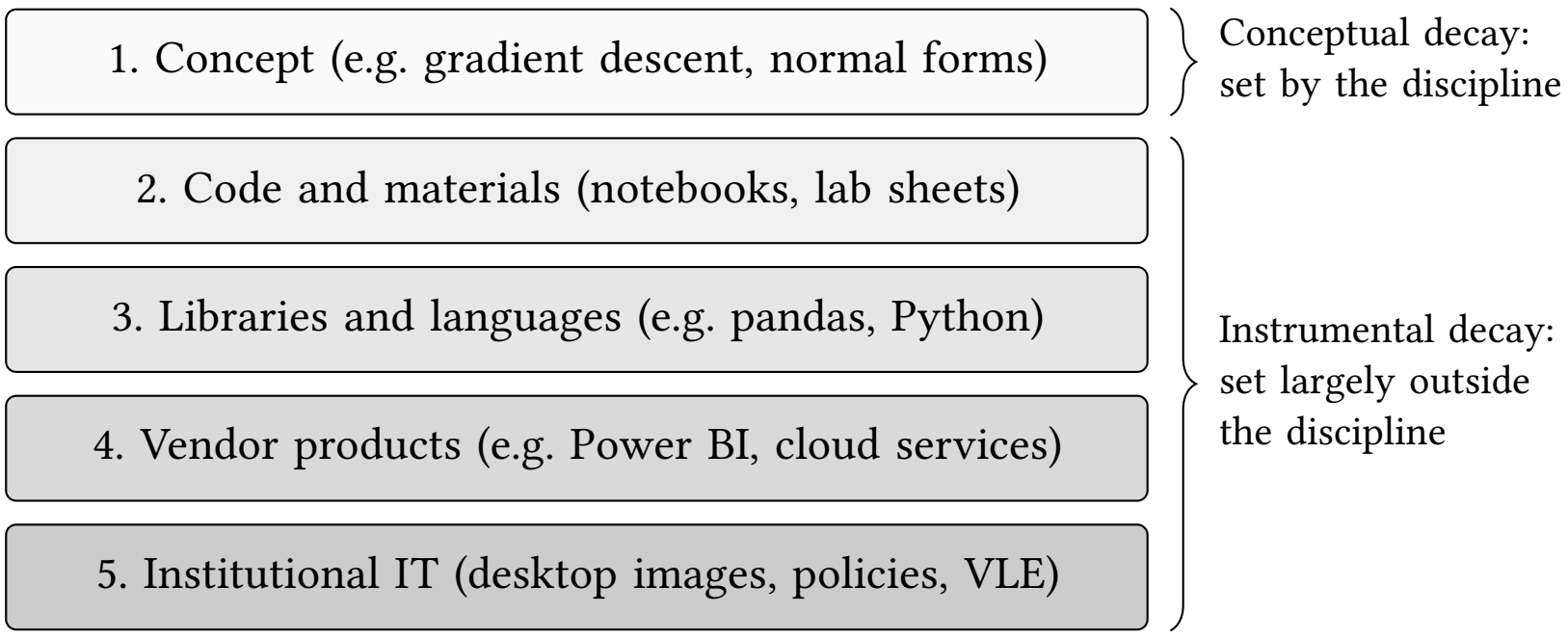

To reason about these sources of change together, we describe a simple model of how teaching materials decay. Each unit of teaching material, such as a laboratory notebook or a practical worksheet, depends upon up to five layers, shown in Fig.~\ref{fig:layers}. These correspond to the sources of change described in Section~\ref{sec:sources}. At the top is the concept being taught. Beneath it are the code and materials that teach it, the libraries and programming languages those materials use, any vendor products involved, and finally the institutional IT on which everything runs. Change in the top layer is set by the discipline itself, and change in the lower four largely by others. As a failure in any one layer can stop the material working, we begin with the simplest case, a single dependency. Consider a lab exercise that depends upon a single library. In any given year there is some chance that a change to the library will stop the exercise working. We describe how often such changes occur with a rate, written $\lambda$, measured in changes per year. If changes occur at random at a steady rate, the probability that the exercise has not yet been affected $t$ years after it was written is,
\begin{equation}\label{eq:survival-one}
  S(t) = e^{-\lambda t},
\end{equation}
where $e$ is the mathematical constant used to describe processes that decline at a steady proportional rate. Then $S(t)$ equals 1 when the exercise is written, and falls towards zero as time passes. How quickly it falls can be described by a single number, the `half-life'. This is the time by which there is an even chance that a change has occurred, i.e.\ the time $t$ at which $S(t) = 1/2$. A short calculation\footnote{Solving $e^{-\lambda t} = 1/2$ for $t$ gives $t = \ln 2/\lambda$, where $\ln 2 \approx 0.69$ is the natural logarithm of 2.} shows that this happens after about $0.69/\lambda$ years. In other words, the half-life is simply 0.69 divided by the number of changes a year. The more often a library changes, the shorter its half-life. The rate $\lambda$ is not universal. It differs from one library or course to another. For example, a library that changes about once a year ($\lambda = 1$) has a half-life of about eight months, and one that changes twice a year ($\lambda = 2$) about four. The values of $\lambda$ for each type of course are measured in Section~\ref{sec:results}.

Most exercises depend upon several components at once, and a change to just one can stop the exercise working. The more components an exercise relies upon, the more likely it is that at least one has changed. If each component changes independently of the others, an oversimplification that does not capture interactions between them, their rates simply add. Then the chance that the exercise remains unaffected after $t$ years is,
\begin{equation}\label{eq:survival}
  S(t) = e^{-(\lambda_c + \lambda_1 + \lambda_2 + \dots + \lambda_n)\, t},
\end{equation}
where $\lambda_c$ is the rate of conceptual change, and $\lambda_1$ to $\lambda_n$ are the rates of change of each of the $n$ software components. An exercise with many dependencies is therefore affected sooner than any single dependency would suggest. The software rates can be measured from release data, and are reported, with the half-lives they imply, in Section~\ref{sec:results}. The rate of conceptual change is far harder to measure and is not estimated here. The reported half-lives therefore reflect software change alone, and would be shorter if conceptual change were included.
\subsection{From change to maintenance time}
Change creates two kinds of work. First, whenever a change occurs, material must be checked before it is used again. Second, a change that breaks the material must be repaired. Consider a module that is taught once a year, and let $m$ be the maintenance it requires each year for every contact hour. Then,
\begin{equation}\label{eq:maintenance}
  m = h\left(1 - e^{-\lambda}\right) + c\,f\,k\left(1 - e^{-p\lambda s}\right) ,
\end{equation}
where $\lambda$ is the number of changes a year affecting the module's software, as in equation~(\ref{eq:survival}), $h$ is the time needed to check one contact hour of material, $p$ is the probability that a change breaks something the course uses, $s$ is the share of the module's sessions that a breaking change affects, $c$ is the time originally taken to create one contact hour of material, $f$ is the fraction of that material a repair changes, and $k$ is how many times longer a repair takes than writing that material afresh. Here a change breaks the material when it stops an exercise running, alters its results, or leaves its instructions out of step with what students see. The first term is the time spent checking, as $1 - e^{-\lambda}$ is the probability that at least one change occurs during the year, requiring every session to be checked. The second is the time spent on repair, where $1 - e^{-p\lambda s}$ is the share of sessions broken at least once during the year. This share cannot exceed one, as a session broken twice is repaired once before the next delivery. The factor $k$ allows for the time needed to find the cause of a failure, and would be expected to rise with the number of layers involved. The equation omits maintenance deferred from earlier years, which may grow as changes accumulate, and time lost to changes in institutional IT.


\section{Data and analyses}\label{sec:experiments}
To estimate a course's maintenance time with equation~(\ref{eq:maintenance}), we first need its rate of software change, $\lambda$. Unlike the rate of conceptual change, it can be measured directly from public data, and so provides the evidence of decay that Section~\ref{sec:intro} set out to obtain. Two analyses measure $\lambda$, one counting how often a course must be checked to stay current, the other how often it is forced to change. 
\subsection{Data}
To perform these analyses, we compiled a dataset of 2,341 dated events for 23 software tools. Each event was either the release of a new version or the end of support for an existing one. The events come from four kinds of public source: (i) the PyPI and npm package registries, which record when each version of a Python or JavaScript library was published; (ii) the endoflife.date project \citep{endoflifedate}, which records release and end-of-support dates for programming languages, databases and operating systems; (iii) histories published by the maintainers themselves, including PHP's release notes and list of unsupported versions, the release history of Python, Oracle's history of MySQL, the jQuery project history and the Eclipse Foundation's list of releases \citep{phpnews,phpeol,cpythonhistory,mysqlblog,jqueryhistory,eclipsereleases}; and (iv) Wikipedia's tables of Windows versions, Python versions and JavaScript language editions \citep{wikiwindows,wikipython,wikiecmascript}. Every event records its source, the precision of its date, and a note wherever sources disagreed, in which case the maintainer's own record was preferred. For Windows~10 and 11, the dataset records the end-of-support dates for the Enterprise edition used on institutional machines. The complete dataset is provided as supplementary material. No ethics review was sought, as the study used only publicly available data and involved no human participants.
\subsection{Course types}
To relate these events to teaching, we define eight types of computing course (Table~\ref{tab:courses}), each using the software typical of courses at the time it was written. All are assumed to be taught on Windows machines. The definitions are representative of real courses but not exhaustive. Some tools used in teaching could not be included, as they do not publish complete version histories.
\begin{table}[t]
  \centering
  \small
  \caption{Course types and the software each depends upon. `From' is the first year for which the relevant tools are available in the sources used.}
  \label{tab:courses}
  \begin{tabularx}{\linewidth}{@{}p{3.3cm}Lp{1.1cm}@{}}
    \toprule
    Course type & Software used (years in which a newly written course would include each item) & From \\
    \midrule
    Python programming & Windows; Python & 2000 \\
    Java programming & Windows; Oracle JDK; Eclipse IDE (from 2006) & 2000 \\
    Database systems & Windows; PostgreSQL & 2000 \\
    Web databases & Windows; MySQL; PHP (to 2015); Node.js and the mysql2 driver (from 2016) & 2000 \\
    Web development & Windows; JavaScript language editions; PHP (to 2015); jQuery (2007--2019); Node.js, Express and React (from 2016) & 2000 \\
    Data science & Windows; Python; NumPy; pandas; Matplotlib; IPython (to 2014), Jupyter Notebook (2015--2019) or JupyterLab (from 2020) & 2010 \\
    Machine learning & The data science software, plus scikit-learn & 2012 \\
    Deep learning & Windows; Python; NumPy; Jupyter; TensorFlow and Keras (2017--2019) or PyTorch (from 2020) & 2017 \\
    \midrule
    Baseline & Windows only & 2000 \\
    \bottomrule
  \end{tabularx}
\end{table}

\subsection{Change points, pinned versions and counting rules}
Two ideas are central to the analyses. The first is the `change point': any occasion on which a new feature release or major version of a course's software is published.  A change point does not mean that teaching materials break, only that they must be checked. Someone must confirm that the course's instructions, examples and exercises still work and still match what students will see, and revise them if not. Patch releases, which fix errors without adding features, are not counted as change points. New editions of the JavaScript language are counted as change points for web development, as they alter the language being taught, but other changes in knowledge, such as new curriculum guidelines or security standards, are not.

The second idea is `pinning': fixing the exact version of each piece of software a course uses, and continuing to use it as newer versions appear, much as a module might keep using an older edition of a textbook. A pinned course avoids most change points, but not indefinitely. Suppliers eventually stop supporting old versions, which then receive no further security fixes, and institutional IT services will reasonably decline to install them, so that the course is forced to move to a newer version.

These ideas give three counting rules, under which all results are reported: (i) every feature and major release, and (ii) major releases only, both counted in Analysis 1, and (iii) forced changes only, i.e.\ those a pinned course must make when support ends, counted in Analysis 2. Some libraries publish feature releases almost monthly, many changing nothing meaningful, so counting every feature release gives an upper bound on the number of feature and major releases that may break a course. Under each rule, change is counted between 2000 and the end of 2025; events outside this period serve only to establish which versions were current, and still supported, when a course was written.
\subsection{The baseline}
Judging whether a course faces many change points or few requires a point of comparison. Ideally this would be a course affected only by the top layer in Fig.~\ref{fig:layers}, i.e.\ by conceptual decay alone, but this is not recorded. The next best is the bottom layer, institutional IT, which every course shares regardless of subject. Within it, the operating system changes less often than the libraries and vendor products above it and, unlike most institutional changes, its version history is publicly available. We therefore define a hypothetical `baseline' course whose teaching materials depend upon nothing except the operating system. This provides a minimal and measurable level of software change against which other courses can be compared.
\subsection{Analysis 1: counting new releases}
The first analysis counts the change points in a course's software. A course is assumed to be written on 1\textsuperscript{st} September of a given year, using the tools typical of courses at that time (Table~\ref{tab:courses}), which are then kept fixed. Every change point affecting them over the following five years, from 1\textsuperscript{st} September of the year of writing to 1\textsuperscript{st} September five years later, is counted and divided by five to give the number of change points per year. The time until the first change point, and the number of change points arising from the operating system, are also recorded. This is repeated for every year of writing. These run from the first year in which the course type could have been written up to 2020, the last with five full years of history. Consecutive five-year windows therefore overlap, so a course written in 2012 and one written in 2013 share four of their five years. The results are averaged across years of writing, summarising each course type by its mean number of change points per year and the median time until its first change point. Each course is compared with the baseline over the same years of writing. Finally, to show the cumulative effect over a longer period, courses written in 2015 are followed until the end of 2025.
\subsection{Analysis 2: counting end-of-support events}
The second analysis uses the same courses and five-year windows, but counts only the occasions on which a course must change because the software it uses ceases to be supported. A course is assumed to pin the versions used when it was written, and to replace a version only when its support ends. It then moves to the newest version supported, which is pinned in turn. These forced changes are counted in each window, and averaged across years of writing as in Analysis 1. Only software with published end-of-support dates (Windows, Python, Java, PHP, MySQL, PostgreSQL and Node.js) can force a change.
\section{Results}\label{sec:results}
\begin{figure}[htp]
  \centering
  \includegraphics[width=\linewidth]{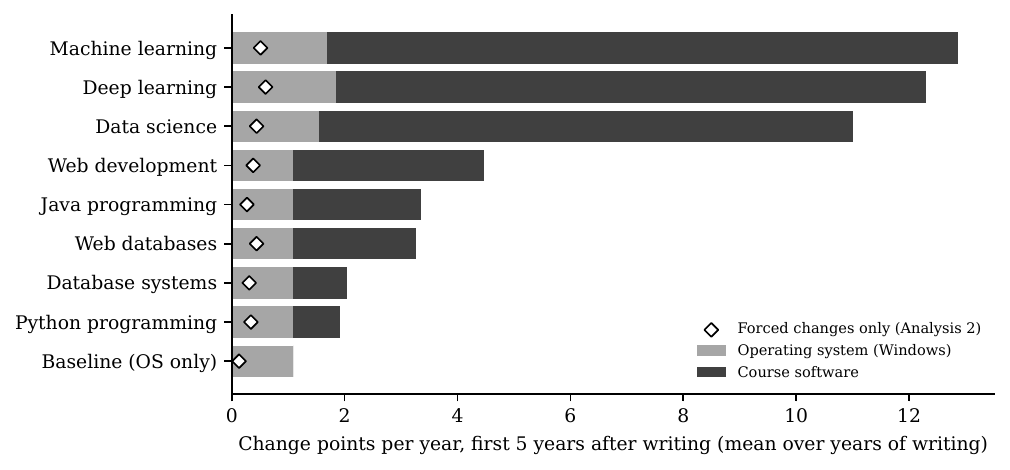}
  \Description{Horizontal stacked bar chart of the mean number of change points per year in the five years after a course is written, for eight course types and the baseline. Each bar is split into changes from the operating system and from the course's own software. Machine learning, deep learning and data science have approximately 11 to 13 a year, web development approximately 4.5, Java programming and web databases approximately 3.3, database systems and Python programming approximately 2, and the baseline approximately 1.1. Diamonds mark forced changes, between approximately 0.1 and 0.6 a year.}
  \caption{Bar chart showing the average number of change points per year in the five years after a course is written, split into changes from the operating system (Windows) and from the course's own software (Analysis 1, every new release counted). Diamonds show the average number of forced changes per year (Analysis 2). The operating system part of the data science, machine learning and deep learning bars exceeds the whole baseline bar, as more of their years of writing fall after Windows began twice-yearly feature updates (Section~\ref{sec:sameyears}).}
  \label{fig:cpcompare}
\end{figure}

The results of Analysis 1 show that data science and machine learning courses meet rapid software change. They encounter a new release roughly once every four to five weeks, against roughly once a year for the baseline. The results of Analysis 2 show that software-dependent courses were forced to change roughly every 1.7 to 3.7 years, against approximately every eight years for the baseline. Results for the first five years after writing are summarised in Table~\ref{tab:results} and Fig.~\ref{fig:cpcompare}. 
\begin{table}[t]
  \centering
  \small
  \caption{How often each type of course had to change in the five years after it was written.}
  \label{tab:results}
  \resizebox{\linewidth}{!}{%
  \begin{tabular}{@{}llrrrrr@{}}
    \toprule
     & & \multicolumn{3}{c}{New releases (Analysis 1)} & \makecell{End of support\\(Analysis 2)} & \\
    \cmidrule(lr){3-5}\cmidrule(lr){6-6}
    Course type & \makecell[l]{Years in which\\courses were written} & \makecell{Changes a year,\\counting every\\new release} & \makecell{Of which\\caused by\\Windows} & \makecell{Changes a year,\\counting major\\versions only} & \makecell{Forced changes\\a year} & \makecell{Median years\\until the first\\change} \\
    \midrule
    Machine learning & 2012--2020 & 12.87 & 1.69 & 1.29 & 0.51 & 0.04 \\
    Deep learning & 2017--2020 & 12.30 & 1.85 & 0.85 & 0.60 & 0.05 \\
    Data science & 2010--2020 & 11.00 & 1.55 & 1.22 & 0.44 & 0.05 \\
    Web development & 2000--2020 & 4.47 & 1.09 & 1.12 & 0.38 & 0.17 \\
    Java programming & 2000--2020 & 3.34 & 1.09 & 1.08 & 0.27 & 0.28 \\
    Web databases & 2000--2020 & 3.26 & 1.09 & 1.04 & 0.44 & 0.15 \\
    Database systems & 2000--2020 & 2.04 & 1.09 & 1.20 & 0.31 & 0.15 \\
    Python programming & 2000--2020 & 1.91 & 1.09 & 0.30 & 0.34 & 0.15 \\
    \midrule
    Baseline & 2000--2020 & 1.09 & 1.09 & 0.25 & 0.13 & 0.48 \\
    \bottomrule
  \end{tabular}}
\end{table}
\subsection{Analysis 1 results}
\begin{figure}[t]
  \centering
  \includegraphics[width=\linewidth]{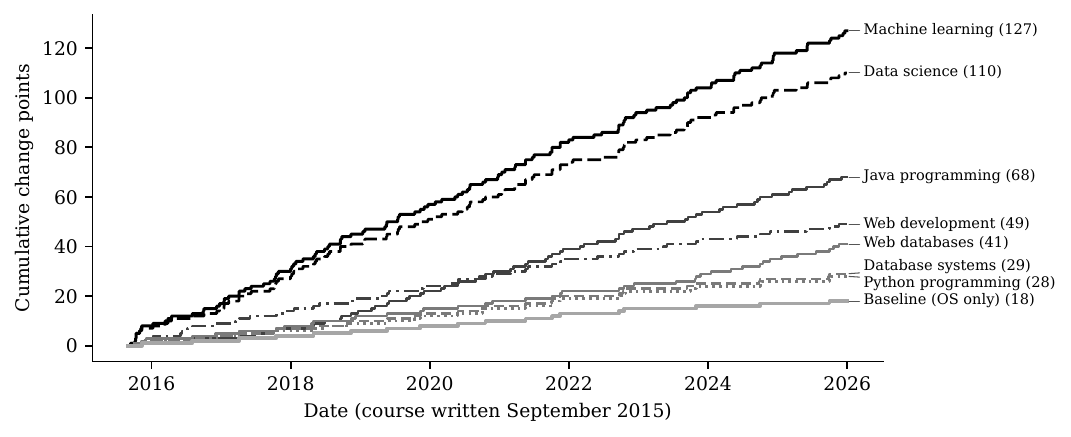}
  \Description{Step plot of cumulative change points from September 2015 to December 2025 for each course type written in 2015. Machine learning rises to 127 and data science to 110, followed by Java programming at 68, web development at 49, web databases at 41, database systems at 29, Python programming at 28 and the baseline at 18.}
  \caption{Step plot showing cumulative change points for each course type written in 2015 (Analysis 1, all releases). Deep learning is absent, as its first year of writing is 2017.}
  \label{fig:cpcumulative}
\end{figure}

Every software-dependent course type faced more change points than the baseline. Courses in machine learning, deep learning and data science faced 11.0 to 12.9 change points a year in their first five years, most of them arising from the course's own software. Web development faced 4.5 a year, Java programming and web databases $\sim$3.3, and database systems and Python programming $\sim$2.0. The first change point normally arrived within three weeks of a data-oriented course being written (median 0.04 to 0.05 years), within two to four months for the other software-dependent courses (0.15 to 0.28 years), and after approximately six months for the baseline (0.48 years). The cumulative effect is shown in Fig.~\ref{fig:cpcumulative}, for courses written in September 2015 and followed until the end of 2025. Over that period a machine learning course faced 127 change points, arising from Jupyter Notebook (24), NumPy (22), pandas (19), Windows (18), Matplotlib (17), scikit-learn (17) and Python (10). A data science course faced 110 change points, Java programming 68, web development 49, web databases 41, database systems 29, Python programming 28, and the baseline 18.

The rate of change also depends upon when a course was written, though not in the same direction for every course. Machine learning and data science courses met consistently high rates, of 11.8 to 15.4 and 8.4 to 14.2 change points a year respectively, with those written after 2015 meeting slightly fewer than those written earlier (0.88 and 0.92 times the earlier rate). This reflects the notebook environment used for later courses rather than the core libraries not changing. Courses written up to 2014 used IPython, which released new versions more often than the Jupyter tools that replaced it, whilst rates for Windows, Python, NumPy and scikit-learn all rose. Rates rose more markedly for Java, the web courses and the baseline in courses written after 2015. This coincides with Java's move to a six-monthly release cycle, the Eclipse Foundation's move to quarterly releases \citep{eclipsereleases}, and twice-yearly feature updates to Windows~10 \citep{wikiwindows}. Deep learning courses, written only from 2017, are too few to show a trend.
\subsection{Analysis 2 results}
Counting only the forced changes when software ceased to be supported, courses had to change 0.27 to 0.60 times a year, i.e.\ roughly every 1.7 to 3.7 years. This is against 0.13 times a year, or roughly every 7.7 years, for the baseline averaged from 2000. Courses written in 2015 and followed until the end of 2025 were forced to change seven to nine times, against five times for the baseline. These are lower bounds, as only software with published end-of-support dates can force a change. For machine learning courses, for example, NumPy, pandas, Matplotlib, scikit-learn and Jupyter never force a change in this analysis. Forced change is therefore understated for the data-oriented courses.

\subsection{Rates of change and implied half-lives}
\begin{figure}[htp]
  \centering
  \includegraphics[width=\linewidth]{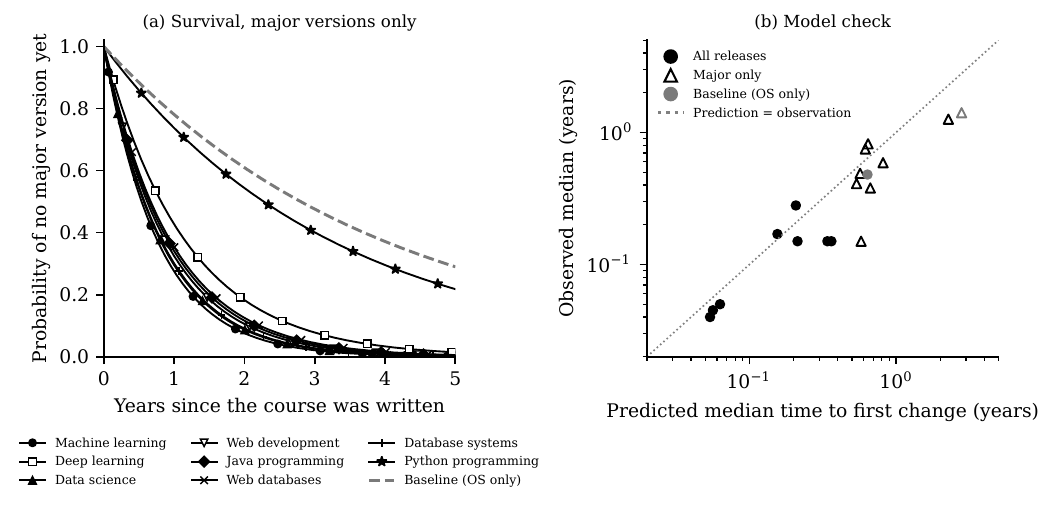}
  \Description{Two panels. The left panel shows, for each course type, the probability that no major software version has yet been released, falling over five years after a course is written; the curves for the baseline and Python programming fall most slowly. The right panel is a log-scale scatter plot of observed against predicted median time to the first change point, for all releases and for major versions only, with most points close to the line where prediction equals observation.}
  \caption{(a) Line plot showing the probability that no major version of a course's software has yet been released, against time since the course was written. (b) Scatter plot comparing the predicted and observed median time to the first change point, for all releases (circles) and major versions only (triangles). Points below the dotted line indicate that change arrived sooner than predicted.}
  \label{fig:ratescheck}
\end{figure}

The measured rate of change can be used to assign a value to $\lambda$ in equation~(\ref{eq:survival}). This yields the half-life of each course type, i.e.\ the time by which there is an even chance that its software has changed. The half-lives implied by each counting rule are listed in Table~\ref{tab:halflife}, and the corresponding survival curves for major software versions are shown in Fig.~\ref{fig:ratescheck}(a). Counting all releases, the half-life of a machine learning course was about three weeks, against about eight months for the baseline. Counting major versions only, courses in data science, machine learning, deep learning, web development, Java and databases had half-lives of about six to ten months, against 2.3 years for Python programming and 2.8 years for the baseline. Counting forced changes only, half-lives ranged from 1.2 to 2.6 years, against 5.2 years for the baseline.
\begin{table}[t]
  \centering
  \small
  \caption{Half-life of each type of course, from the rates in Table~\ref{tab:results}.}
  \label{tab:halflife}
  \begin{tabular}{@{}lrrr@{}}
    \toprule
     & \multicolumn{3}{c}{Half-life in years} \\
    \cmidrule(lr){2-4}
    Course type & \makecell{Counting every\\new release} & \makecell{Counting major\\versions only} & \makecell{Counting forced\\changes only} \\
    \midrule
    Machine learning & 0.05 & 0.54 & 1.36 \\
    Deep learning & 0.06 & 0.82 & 1.16 \\
    Data science & 0.06 & 0.57 & 1.59 \\
    Web development & 0.16 & 0.62 & 1.82 \\
    Java programming & 0.21 & 0.64 & 2.60 \\
    Web databases & 0.21 & 0.67 & 1.58 \\
    Database systems & 0.34 & 0.58 & 2.21 \\
    Python programming & 0.36 & 2.27 & 2.02 \\
    \midrule
    Baseline & 0.64 & 2.80 & 5.20 \\
    \bottomrule
  \end{tabular}
\end{table}

Equation~(\ref{eq:survival-one}) assumes that changes arrive at random at a steady rate. This assumption can be checked, as it predicts that the median time to the first change point should be $0.69/\lambda$. The comparison is shown in Fig.~\ref{fig:ratescheck}(b). For the data-oriented courses the observed and predicted medians agree closely (for example 0.04 and 0.05 years for machine learning). For most of the other courses the observed medians were shorter than predicted, by up to a factor of about two and a half; for web development and Java they were somewhat longer. Part of this difference is expected, as many projects release on fixed schedules rather than at random, and for releases at regular intervals the median time to the first change point is nearer $0.5/\lambda$. Yet the model is a reasonable approximation, and where it errs it typically understates how soon change arrives.

\subsection{Robustness of the results}\label{sec:sameyears}\label{sec:uncounted}
Three checks test whether these findings depend upon how the baseline is defined, which releases are counted, and when courses were written. First, Windows has changed more often since 2015, so the baseline averaged from 2000 understates the rate faced by courses written later. Each course was therefore also compared with the baseline over the same years of writing (Table~\ref{tab:baseline}). Counting all releases, software-dependent courses faced 1.8 to 7.6 times the baseline rate, and counting forced changes only, 1.5 to 3.3 times. Second, counting major releases only, rates fell to between 0.30 and 1.29 a year. Every software-dependent course still exceeded the baseline, Python programming most narrowly at 1.23 times. Database systems ranks higher under this rule, as PostgreSQL numbers each annual release as a major version, and deep learning lower, as TensorFlow and PyTorch have had few major versions. Third, rates for courses written up to 2015 did not predict those for courses written afterwards. Apart from data science and machine learning, whose slight fall reflects the change of notebook tool described above, later courses faced between 1.6 times (Python programming, database systems) and 3.7 times (Java programming) the earlier rate, and the baseline 2.2 times, partly because releases have become smaller and more frequent. Under every check, every software-dependent course met more change than the baseline.

The counts nonetheless have limits, which are greatest for the data-oriented courses. Their libraries rarely publish major versions or end-of-support dates. This means NumPy, pandas, Matplotlib, scikit-learn and Jupyter can never force a change in Analysis 2. Nor does Analysis 2 carry forced changes through to dependent tools. A course forced onto a new version of Python, for example, may also have to upgrade the libraries built upon it. Together, these explain why the forced-change ratios are lowest for these courses, even though they had the highest rates of feature releases of any course type. Their content also changes through new methods, new libraries and changes in recommended practice, none of which is recorded by a version number. Thus although counting every feature release overstates the number of releases that break a course, the counts as a whole understate the change a course experiences, as they omit change that is not announced through version numbers or support dates, including changes to vendor products and institutional IT.

\begin{table}[t]
  \centering
  \small
  \caption{How many times as much change each type of course met as the baseline written in the same years.}
  \label{tab:baseline}
  \begin{tabular}{@{}llrrr@{}}
    \toprule
     & & \multicolumn{3}{c}{Times as much change as the baseline} \\
    \cmidrule(lr){3-5}
    Course type & \makecell[l]{Years in which\\courses were written} & \makecell{Counting every\\new release} & \makecell{Counting major\\versions only} & \makecell{Counting forced\\changes only} \\
    \midrule
    Machine learning & 2012--2020 & 7.62 & 7.25 & 1.64 \\
    Data science & 2010--2020 & 7.12 & 5.58 & 1.71 \\
    Deep learning & 2017--2020 & 6.65 & 4.25 & 1.50 \\
    Web development & 2000--2020 & 4.11 & 4.54 & 2.86 \\
    Java programming & 2000--2020 & 3.08 & 4.35 & 2.00 \\
    Web databases & 2000--2020 & 3.00 & 4.19 & 3.29 \\
    Database systems & 2000--2020 & 1.88 & 4.85 & 2.36 \\
    Python programming & 2000--2020 & 1.76 & 1.23 & 2.57 \\
    \bottomrule
  \end{tabular}
\end{table}

\section{Estimating maintenance time}\label{sec:maintenance}
The analyses show that every software-dependent course meets more change than the baseline, however that change is counted. We now ask what that change costs in time. To do so, we run a simulation experiment, using each course's measured rate of change as $\lambda$ in equation~(\ref{eq:maintenance}), counting every new release (Table~\ref{tab:results}). As version numbers are an unreliable guide to compatibility \citep{raemaekers2017}, feature and major releases are treated alike, and either may break a course. Besides $\lambda$, equation~(\ref{eq:maintenance}) requires six quantities: the time taken to create ($c$) and check ($h$) teaching materials, the fraction of material a repair changes ($f$), how many times longer a repair takes than writing the material afresh ($k$), the probability that a change breaks the material ($p$), and the share of a module a break affects ($s$). None of these is recorded for teaching materials by higher education providers or in any public source. Collecting them directly would require detailed time-use records from teaching staff across several institutions and years, and all vary greatly between courses and between members of staff. We therefore allow each to vary across a range set from published sources. For the time taken to create materials, published allowances and reported practice differ. For the remaining quantities, decades of research on testing and repairing software offer guidance. The range used for each of the six quantities is given in Table~\ref{tab:ranges}.

\begin{table}[t]
  \centering
  \small
  \caption{The range of each quantity and its basis.}
  \label{tab:ranges}
  \begin{tabularx}{\linewidth}{@{}p{3.4cm}rrL@{}}
    \toprule
    Quantity & Lowest & Highest & Basis \\
    \midrule
    $c$, time to create one contact hour of material & 3 h & 10 h & Development time one framework suggests for new undergraduate teaching \citep{galway2018}, to the upper end of the 8 to 10 hours academics report taking to prepare a lecture or tutorial \citep{kenny2017} \\
    $h$, time to check one contact hour & 3 min & 1 h & A brief look for visible changes, to working through every session at the pace it is taught; well below the half of a project's schedule that \citet{brooks1975} allots to testing \\
    $p$, probability that a release breaks something the course uses & 0 & 1/3 & Never, to the share of releases that broke compatibility in the Maven repository \citep{raemaekers2017} \\
    $s$, share of sessions a breaking change affects & 1/24 & 1/2 & One session of a 24-session module, to half of the module \\
    $f$, fraction of an affected session that must be changed & 10\% & 50\% & Renaming a few functions, to rewriting most of an exercise; repair cost is proportional to this fraction, as in the COCOMO model \citep{boehm1981} \\
    $k$, time for a repair as a multiple of writing the material afresh & 1.1 & 2.38 & The lowest addition COCOMO II makes for understanding software (10\%) \citep{boehm2000}, to the 138\% implied by developers spending 58\% of their time understanding code \citep{xia2018} \\
    \bottomrule
  \end{tabularx}
\end{table}
\begin{table}[t]
  \centering
  \small
  \caption{Hours of maintenance needed each year for every contact hour of teaching.}
  \label{tab:maintenance}
  \begin{tabular}{@{}lrrrrrr@{}}
    \toprule
     & \multicolumn{4}{c}{Hours a year per contact hour} & \multicolumn{2}{c}{\makecell{Baseline written in\\the same years}} \\
    \cmidrule(lr){2-5}\cmidrule(lr){6-7}
    Course type & \makecell{Lowest\\assumptions} & Median & \makecell{Middle 90\%\\of simulations} & \makecell{Highest\\assumptions} & Median & Excess \\
    \midrule
    Machine learning & 0.05 & 1.53 & 0.47--4.33 & 11.51 & 0.64 & 0.89 \\
    Deep learning & 0.05 & 1.49 & 0.46--4.26 & 11.37 & 0.68 & 0.81 \\
    Data science & 0.05 & 1.42 & 0.44--4.00 & 11.00 & 0.61 & 0.81 \\
    Web development & 0.05 & 0.98 & 0.30--2.38 & 7.24 & 0.49 & 0.49 \\
    Java programming & 0.05 & 0.88 & 0.26--1.99 & 6.05 & 0.49 & 0.39 \\
    Web databases & 0.05 & 0.87 & 0.26--1.96 & 5.95 & 0.49 & 0.38 \\
    Database systems & 0.04 & 0.71 & 0.21--1.46 & 4.30 & 0.49 & 0.22 \\
    Python programming & 0.04 & 0.69 & 0.20--1.40 & 4.10 & 0.49 & 0.20 \\
    \midrule
    Baseline & 0.03 & 0.49 & 0.14--0.94 & 2.63 & 0.49 & 0.00 \\
    \bottomrule
  \end{tabular}
\end{table}
\subsection{Simulated maintenance time}
\begin{figure}[t]
  \centering
  \includegraphics[width=\linewidth]{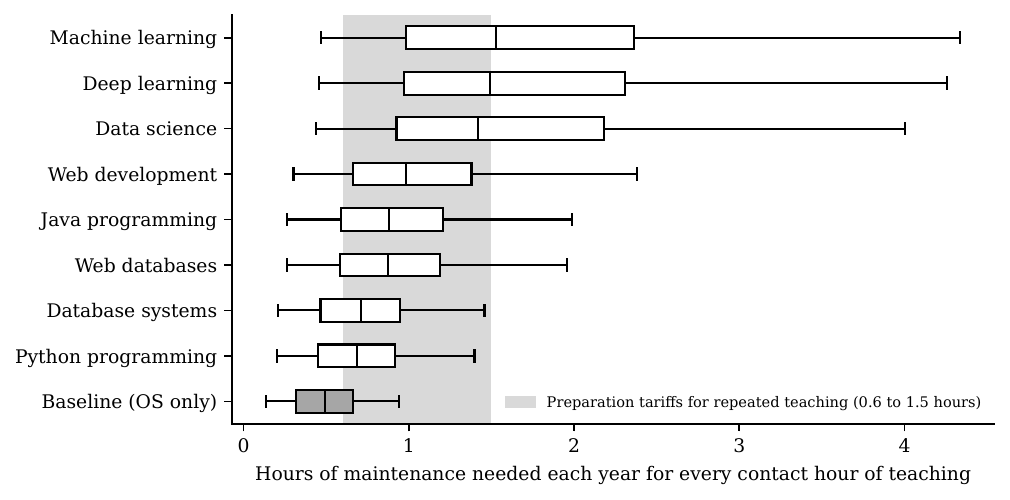}
  \Description{Horizontal box plots of the hours of maintenance needed each year for every contact hour of teaching, for eight course types and the baseline, across 10,000 simulations. Medians range from about 1.5 for machine learning, deep learning and data science to about 0.5 for the baseline. A shaded band from 0.6 to 1.5 hours marks the preparation tariffs for repeated teaching.}
  \caption{Box plot showing the hours of maintenance needed each year for every contact hour of teaching. Boxes span the middle half of the results, whiskers the middle 90\%, and the vertical line marks the median. The shaded band marks the preparation tariffs for repeated teaching.}
  \label{fig:maintenance}
\end{figure}

Rather than choose a single value for each quantity, we drew each at random from its range, 10,000 times, and recorded the resulting maintenance each time. The results are summarised by their median, which describes the middle of the assumed ranges rather than an empirical central estimate. Each course was compared with the baseline written in the same years, as in Section~\ref{sec:sameyears}, under the same draws. The excess is the difference between the two medians. The results are summarised in Table~\ref{tab:maintenance} and Fig.~\ref{fig:maintenance}, where they are set against the preparation tariffs for repeated teaching of 0.6 to 1.5 hours per contact hour (see Section~\ref{sec:allocation}).

Table~\ref{tab:module} expresses these results for a hypothetical module of 24 contact hours, taught through twelve lectures and twelve tutorials, whose materials took 72 to 240 hours to create. The maintenance it needs each year depends heavily upon the assumptions. Under the most optimistic assumptions, no release breaks anything, and maintenance is a brief look over each session, taking approximately an hour a year whatever the type of course. Under the most demanding, every check is a full run-through and a third of releases break something, each affecting half of the module. In that case, maintenance alone takes from 63 hours a year for the baseline to 276 hours for the fastest-changing courses, or more than seven working weeks, on top of the time spent creating the materials. Between these extremes, the median across the assumed ranges was 34 to 37 hours a year for data science, machine learning and deep learning, approximately a working week. For the other software-dependent courses, it was 17 to 24 hours. The same module, depending only upon the operating system and written in the same years, would need 15 to 16 hours. The software of the fastest-changing courses therefore adds 19 to 22 hours a year.

These figures scale with contact hours only because the model assumes that every session depends upon software to the same extent. In practice, maintenance grows with the number of exercises that depend upon changing software. The number of such exercises usually rises with contact hours, as a longer module typically contains more laboratory sessions. A module of 48 contact hours with the same mix of material would therefore need roughly twice as much maintenance. Between types of course, however, it is exposure to software that drives the difference (Section~\ref{sec:included}). As academic staff typically teach several modules, the burden accumulates. Four software-dependent modules of 24 contact hours would need a median of 70 to 150 maintenance hours a year.

\begin{table}[t]
  \centering
  \small
  \caption{Hours of maintenance needed each year for a module of 24 contact hours. `Lowest' and `Highest' give the result when every quantity takes its lowest or highest value. Weeks are working weeks of 37 hours.}
  \label{tab:module}
  \setlength{\tabcolsep}{3.8pt}
  \begin{tabular}{@{}lrrrrrrr@{}}
    \toprule
     & \multicolumn{4}{c}{Hours a year for the whole module} & \multicolumn{2}{c}{\makecell{Baseline\\(same years)}} & \\
    \cmidrule(lr){2-5}\cmidrule(lr){6-7}
    Course type & Lowest & Median & \makecell{Middle\\90\%} & Highest & Median & Excess & \makecell{Median\\(weeks)} \\
    \midrule
    Machine learning & 1 & 37 & 11--104 & 276 & 15 & 22 & 1.0 \\
    Deep learning & 1 & 36 & 11--102 & 273 & 16 & 20 & 1.0 \\
    Data science & 1 & 34 & 10--96 & 264 & 15 & 19 & 0.9 \\
    Web development & 1 & 24 & 7--57 & 174 & 12 & 12 & 0.6 \\
    Java programming & 1 & 21 & 6--48 & 145 & 12 & 9 & 0.6 \\
    Web databases & 1 & 21 & 6--47 & 143 & 12 & 9 & 0.6 \\
    Database systems & 1 & 17 & 5--35 & 103 & 12 & 5 & 0.5 \\
    Python programming & 1 & 17 & 5--34 & 98 & 12 & 5 & 0.4 \\
    \midrule
    Baseline & 1 & 12 & 3--23 & 63 & 12 & 0 & 0.3 \\
    \bottomrule
  \end{tabular}
\end{table}

As every software-dependent course met more change than the baseline written in the same years, it needs more maintenance whatever values are assumed. At the median, data science, machine learning and deep learning courses needed 2.2 to 2.4 times as much as the baseline, and the other courses 1.4 to 2.0 times as much. These ratios are smaller than those for change points (Table~\ref{tab:baseline}). Once a course's software changes more than a few times a year, a check is needed before almost every delivery, so that further change adds mainly to repairs rather than to checking.

In hours, the excess over the baseline varies between courses, and so cannot be met by a uniform tariff. For data science, machine learning and deep learning, the excess is 0.8 to 0.9 hours a year for every contact hour. This is approximately 55 to 60\% of the most generous teaching preparation tariff in Section~\ref{sec:allocation}, and 1.35 to 1.5 times the smallest. A tariff of one hour per contact hour would therefore need to rise to 1.8 to 1.9 hours to cover the excess. This comparison assumes that existing tariffs already cover the baseline's own maintenance. If they do not, all of the maintenance must be found, not just the excess. For these courses, the median maintenance of 1.42 to 1.53 hours per contact hour would then use up all or nearly all of even the most generous preparation tariff of 1.5 hours. 
\subsection{Interpreting the results}
The results indicate the scale of the maintenance burden, and in several respects they understate it. The counts themselves understate the change courses experience (Section~\ref{sec:uncounted}). Patch releases were not counted, although they too can break code, as monthly Windows updates sometimes do \citep{microsoftwinissues}. Many tools widely used in teaching are also absent from the dataset, including Docker, CUDA, Power BI, SPSS and MATLAB, as are vendor products and institutional IT more generally. Hardware change is also excluded, although new graphics processors and their drivers can require new versions of the software upon which machine learning and deep learning courses depend. The estimates of time omit further work, such as learning a replacement tool when one is withdrawn, as in the AutoML example of Section~\ref{sec:intro}, and adapting materials to new knowledge. Nor do they cover cyber security, where a single repair may mean rebuilding a whole environment of machines (Section~\ref{sec:sources}). The model also treats each component's changes as independent, whereas in practice a change to one often forces change in others. NumPy 2.0, for example, required packages built upon it to be rebuilt (Section~\ref{sec:sources}), so that a single change may create more work than the model allows.

Several of the assumed bounds are also cautious. A check takes at most an hour per contact hour, a breaking change affects at most half of a module, a repair rewrites at most half of a session, and a session broken by several changes is repaired only once. Each module is also assumed to be taught once a year. Against these, two assumptions may overstate maintenance: every feature release is treated as able to break a course, and one break probability is applied to every component (Section~\ref{sec:limitations}). On balance, the estimates are more likely to understate the burden than to overstate it. Individual modules will lie anywhere within these wide ranges, and plausibly beyond them, but across them the burden is substantial, differs systematically between types of course, and is large relative to the time tariffs provide.

Whatever the true size of the burden, the results admit few interpretations. The first is dismissive, holding that version changes do not affect teaching materials, and so no maintenance time need be allocated. Under this view, computing course materials need never be updated in response to changes in computing technology. Such a position is difficult to reconcile with the evidence described in Section~\ref{sec:sources}, and with the practice of software testing, which exists because change causes failure. The second would concede that at least some of these changes require materials to be checked, and some to be repaired. It would then follow that the amount of maintenance required varies by domain, determined principally by exposure to rapidly changing software. Computing disciplines, and others that depend upon fast-changing software, are the most exposed to this maintenance burden. Yet this is rarely acknowledged in workload allocations. Such work necessarily takes time, and the question then becomes where that time comes from. It may already lie within the hours allocated by WAMs, as some frameworks state, in which case institutions should be able to identify how much. If it does not, equation~\eqref{eq:identity} shows that it must be found in one of the ways set out in Section~\ref{sec:allocation}.
\section{Discussion}\label{sec:discussion}

\subsection{Where unallocated maintenance time comes from in practice}
Section~\ref{sec:maintenance} estimated that a 24-contact-hour module in one of the fastest-changing courses needs a median of 34 to 37 hours of maintenance a year. This figure is more likely to understate the need than to overstate it. Where this time is not allocated, equation~\eqref{eq:identity} shows that it must be met from other teaching work, research or other duties, unpaid hours, or deferral. How it is divided between these depends upon how individuals and institutions respond. We now consider the possibilities.

If maintenance is taken from research time, less remains for the outputs rewarded by research assessment, such as the Research Excellence Framework (REF). The effect is difficult to measure, as the REF assesses departments rather than individuals. The loss is likely to be greatest in post-1992 institutions, mostly former polytechnics that gained university status in 1992, where the national contract permits up to 18 hours of scheduled teaching a week \citep{brookes2025,uclan2023}. Teaching loads of this size mean more modules to maintain, and less research time from which to find the hours.

If maintenance is instead done outside contracted hours, it adds to working weeks that are already long. In the University and College Union's (UCU) 2021 survey, academic staff reported working a mean of 50.4 full-time-equivalent hours a week, more than two days beyond their contract \citep{ucu2022}. Their work has also intensified. Of the staff surveyed by \citet{kinman2023}, 68\% said the pace and intensity of their work had increased significantly over three years. Almost a third (29\%) found their workload unmanageable most of the time, and 10\% all of the time. The strain also shows in national measures of wellbeing. The Health and Safety Executive (HSE) assesses wellbeing at work against six psychosocial hazards, which include workload demands, support from managers and colleagues, and control. Control is how much say staff have in the way they do their work. Three national surveys between 2008 and 2014 found wellbeing on these hazards to be well below recommended levels \citep{wray2020}. A later survey of 2,046 staff placed every hazard except control in the HSE's urgent-action band, and found that 53\% showed signs of probable depression \citep{wray2021}. These findings describe the sector as a whole, but the implication for maintenance is clear. Hours worked beyond contract are not spare capacity, and maintenance absorbed in this way adds most to the workloads of staff whose teaching depends most upon software.

Deferral, and time taken from other teaching duties, affect students most directly. Deferred maintenance reaches students as exercises that fail, instructions that no longer match what they see, and results that change without any error. This plausibly affects those working on their own or off-campus machines most, such as commuters and part-time learners. Time taken from other teaching reduces feedback, which the NSS covers in its assessment and feedback theme. It also leaves less time for innovation, as reactive fire-fighting only restores materials to working order. As teaching quality and organisation and management were the best predictors of overall NSS satisfaction from 2007 to 2016 \citep{burgess2018}, such losses could plausibly lower NSS scores.
\subsection{Graduate knowledge and employer needs}
Knowledge decay and content decay can together make a module less current each year. In computing, there are strong reasons to prevent this. The government-commissioned review of computing degrees found that some employers expect graduates to be skilled in current technologies. The review also identified keeping content relevant as a challenge for accreditation \citep{bis2016,shadbolt2016}. Employers also report persistent skills gaps. In cyber security, 44\% of UK businesses have a basic technical skills gap, and the share with basic or advanced gaps has not changed significantly over six years \citep{dsit2024}. The National Cyber Security Centre (NCSC) certifies cyber security degrees, to help applicants and employers judge their quality \citep{ncsccert}. Institutions may gain from keeping certified provision current, yet the work involved stays within a uniform preparation allowance. In England, graduate outcomes are also regulated directly. The Office for Students sets minimum thresholds for the proportion of students who progress into managerial or professional employment or further study. These thresholds are assessed separately for groups of students, including by subject \citep{ofsb3}. Computing departments are therefore judged partly on the employability of their graduates. If maintenance is not properly resourced, graduates are more likely to learn tools and methods that industry has superseded. This may in turn contribute to the skills gaps that employers report.

\subsection{Equity between disciplines}
Maintenance carries a cost in equity as well as in time. Staff teaching software-dependent courses are expected, by default, to keep their teaching current with the software that employers use, as their departments are judged partly on graduate employability as discussed earlier \citep{ofsb3}. Meeting this expectation means developing, testing and maintaining teaching materials that are themselves small software systems, and learning new tools as they appear. This must be done within preparation tariffs that rarely vary by discipline, and fixed allowances for scholarly activity (Section~\ref{sec:allocation}). It also means adopting tools such as containers, not only to limit maintenance, but to reduce demands upon institutional IT, streamline delivery, permit automated testing and keep teaching running when staff are absent. These tools must themselves be learned and maintained. These expectations do not arise in many disciplines where teaching materials change slowly. Yet staff in both cases are allocated time through the same tariffs, and are judged against the same criteria for progression. Uniform treatment of work whose demands differ systematically is not equitable. Fairness has long been a concern in the design of workload models \citep{burgess2003,barrett2007,vardi2009}. Recognising maintenance would be a step towards making these models fairer.

\subsection{Implications for computing education research}
Content decay matters for research as well as for workload. Studies that compare cohorts across years, or that replicate an earlier intervention, may be comparing materials that have changed beneath them. A difference between cohorts could then reflect software change rather than teaching, and reporting the versions of software used would help to separate the two. How decayed materials affect learning is also an open question, for example when an exercise fails or its results no longer match the worked answers (Section~\ref{sec:sources}). More broadly, the half-life and equation~(\ref{eq:maintenance}) give a common way to describe the maintenance demands of different courses, which can be refined as better estimates of its quantities become available. Finally, the time needed to keep teaching current has received little attention (Section~\ref{sec:related}), yet it shapes what students experience.

\subsection{Critique of common objections}
Five objections could be raised against the evidence here or its implications, but none undermines the case for allocating maintenance time.
\begin{itemize}
\item \textit{Maintenance cannot be measured or simulated reliably.} Simulation is an effective way to estimate maintenance time and, until records exist, the only way. Each quantity in the simulations is set according to what published evidence exists. None is fixed at a single value, which could introduce bias. Instead, each varies across a wide range to account for uncertainty. The rates of change themselves were measured from public data. If this objection holds, it holds equally for current tariffs, few of which are derived from measurement (Section~\ref{sec:included}).
\item \textit{Maintenance can be avoided by technical means.} Pinning versions, or packaging software into ``containers'' with tools such as Docker, only defers or relocates maintenance. Pinned versions eventually lose support and security fixes, and drift from current practice. Containers decay too. Many fail to build \citep{henkel2021}, some solely because external dependencies changed \citep{shabani2025}.  Pinning and containerisation must themselves be set up, checked and maintained, so they are forms of maintenance, not alternatives to it.
\item \textit{Courses should teach concepts, not tools.} The two are not easily separated, as even a conceptual demonstration usually needs working code. Departments are also judged partly on graduate employability \citep{ofsb3}, and employers expect skills in current technologies \citep{bis2016,shadbolt2016}. In the fastest-moving areas, the concepts themselves change too (Section~\ref{sec:knowledge}).
  \item \textit{Every field changes.} This is true, but not at the same rate, and for workload allocation it is the rate that matters. The comparison with the baseline isolates the extra change that software brings, on top of any conceptual change.
  \item \textit{AI tools can do the work.} Large language models (LLMs) offer real opportunities in education, alongside real risks \citep{kasneci2023}. They do not, however, remove the need for maintenance time. Models know least about a breaking release when most needed, as their knowledge often ends earlier than reported \citep{cheng2024}. They suggest deprecated features \citep{wangc2025}, invent packages \citep{spracklen2025}, make mistakes \citep{kabir2024}, and lack local knowledge, such as the workaround in Section~\ref{sec:sources}. Hosted models can change markedly within months \citep{chen2024}, adding another versioned dependency to maintain. A fix that runs must still build on knowledge of the cohort \citep{ausubel1968} and of how to teach the subject \citep{shulman1986}. A general-purpose model lacks both, and its lesson plans rarely develop higher-order thinking \citep{trust2025} or achieve constructive alignment \citep{biggs1996}. Given the cost of their education, students may reasonably expect more than AI-generated content too. Most importantly, whoever is accountable for updated material must still check it, including the output of agentic tools. Checking is not trivial. Users often overlook models' errors \citep{kabir2024}, and experienced developers using AI tools took longer on real tasks, whilst believing they had been faster \citep{becker2025}. Time spent prompting, checking and revising is still maintenance time, which by equation~\eqref{eq:identity} must be allocated or found elsewhere.
\end{itemize}
\section{Recommendations}\label{sec:recommendations}
The following recommendations aim to make maintenance visible in workload allocation, and to ensure that staff who teach with software are treated equitably with their colleagues. It is recommended that institutions,
\begin{enumerate}
  \renewcommand{\labelenumi}{(\roman{enumi})}
  \item allocate maintenance through adjustments to existing preparation tariffs by course type, in the same way that WAMs already apply fixed tariffs, using measured (or sensibly estimated) rates of change,
  \item state what share of any preparation tariff is intended for maintenance, so that it can be compared with the need,
  \item where they decide not to allocate maintenance, record which of the sources in equation~(\ref{eq:identity}) is expected to absorb it, and monitor the corresponding indicator, such as research time actually delivered, hours worked beyond contract, staff wellbeing, or the age of teaching materials relative to current software,
  \item recognise the maintenance of teaching materials, and the learning of new tools that it requires, in progression criteria and in allowances for professional development, so that this work is supported and rewarded,
  \item reduce disruption from changes to institutional IT, through teaching-aware change windows, testing reference teaching materials against new desktop images before deployment, notifying academic staff of changes in advance, and considering the teaching time a change costs as well as whether an incident has been closed,
  \item treat time spent using and checking AI tools, including AI-generated materials, as work to be allocated, rather than as a substitute for allocated time.
\end{enumerate}

\section{Limitations}\label{sec:limitations}
Most limitations of this work would lead it to understate the maintenance burden. The counts of change are incomplete. Each course's tools are fixed when it is written, so a change of tool, such as from IPython to Jupyter Notebook, is never counted, and the data may lack a few change events. Other omissions from the counts are discussed in Section~\ref{sec:uncounted}. The time that maintenance takes cannot be counted in the same way. No records of it exist, and collecting them would require time-use records across many institutions and years. Maintenance was therefore simulated across wide ranges set from published sources. The medians describe the scale of maintenance under plausible conditions rather than for any particular module, and as they omit several known costs (Section~\ref{sec:maintenance}), they too are more likely to understate the burden. Other limitations could act in either direction, but none would remove the burden. Every release is treated alike within a simulation, and the upper bound on the break probability, taken from Java libraries, is applied to every component. Yet even if no release broke anything, every software-dependent course would need more maintenance than the baseline, as more frequent change requires more frequent checking. A course that pins its versions would need less maintenance until support ends, but would then face all of the deferred changes at once. The software assigned to each course type is an editorial judgement, but every course includes the baseline's software, so no choice could place a course below the baseline. Finally, the evidence on AI tools concerns particular models at particular times, and the workload frameworks cited are examples rather than a systematic sample. The authors also teach software-dependent modules, and so have an interest in the conclusions.
\section{Summary}\label{sec:summary}
UK universities allocate teaching time through fixed tariffs, typically 0.6 to 1.5 hours of preparation per hour of repeated teaching, which rarely vary by discipline. This paper has examined whether that is enough for computing, where teaching materials depend on software that changes outside an educator's control. As an academic's hours are fixed, any maintenance left unallocated must displace other work, be done without pay, or be deferred. Using 2,341 dated software release and end-of-support events from public sources, we determined how often the software underpinning computing courses changes, and then simulated the maintenance time this requires. Every software-dependent course needed more maintenance than a baseline course depending only on the operating system. The fastest-changing courses, in data science, machine learning and deep learning, needed a median of 1.4 to 1.5 hours of maintenance a year for every contact hour taught. This alone would consume all or nearly all of the most generous teaching preparation tariff, and for a module of 24 contact hours amounts to 34 to 37 hours a year. Even these figures are more likely to understate the true burden than to overstate it. They omit many tools widely used in teaching, changes to institutional IT and hardware, the time needed to learn replacement tools, and the work of adapting materials to new knowledge. Several of the assumed bounds are also cautious. For the fastest-changing courses, the true burden may exceed even the most generous tariff. As the evidence here shows, software changes can break teaching materials, and maintenance is necessary if courses are to remain current. The open question is how much time maintenance takes. The precise amount is difficult to establish, as it depends on the member of staff, the material and whether new tools must be learned. Whatever the amount, tariffs that do not recognise maintenance are unlikely to cover it. We therefore recommend that institutions recognise maintenance explicitly in workload allocation, state what share of their tariffs is intended for it, and monitor where the remainder is found. Doing so matters for fairness between disciplines, and for the wellbeing of staff who teach with software.

\section*{Data availability}
The datasets used in the analyses and simulations, together with a notebook that allows every result to be investigated and reproduced, are available online \anon[(link removed for anonymous review, and the files provided as supplementary material)]{at \url{https://doi.org/10.5281/zenodo.24792596}}. A web page that applies equation~(\ref{eq:maintenance}), with the rates of change in Table~\ref{tab:results} and the ranges in Table~\ref{tab:ranges}, is also provided, so that readers can estimate the maintenance their own modules need and compare it with their preparation tariff.
\section*{Use of generative AI}
Generative AI tools were used to help edit the manuscript, improving its structure and flow and reducing its length, to locate DOIs for references, which were then verified, and to help verify and revise the code used to measure rates of change and run the simulations. The authors reviewed all such content and take full responsibility for it.
%

\bibliographystyle{ACM-Reference-Format}
\bibliography{references}

\end{document}